# Analysis of augmented designs with one- and two-way blocking

Emlyn R. Williams[1], Terence P. Speed[2], Hans-Peter Piepho[3]

[1] Statistical Support Network, Australian National University, Canberra ACT, Australia

[2] Walter and Eliza Hall Institute of Medical Research, Parkville, Australia

[3] Biostatistics Unit, Institute of Crop Science, University of Hohenheim, Stuttgart, Germany

## Abstract

When a large number of treatments need to be tested, resources may be so limited that replication of the treatments of interest is precluded. In these settings, augmented designs are useful, which allow local control via experimental units allocated to checks that are replicated multiple times. Analysis of data from such designs corrects observations of unreplicated treatments using adjustments for block effects estimated from the replicated checks. Different forms of correction have been proposed in the past, but which of these methods is preferable in any given setting, remains an important practical question. This paper therefore considers the optimal form of the correction under a linear model with treatment and block effects. We identify settings in which the adjustment takes a form related to an analysis of covariance, meaning that the adjustment term is of the same form for all unreplicated treatments. Closer inspection of our closed-form results reveals that analysis-of-covariance type of adjustment is forthcoming in designs with one-way blocking, when the treatment design for checks is orthogonal to blocks. The result does not extend to two-dimensional blocking. It is further shown that the adjustment term generally only depends on checks, when a linear model with fixed treatment effects is assumed. We illustrate the main results using a real dataset from variety testing and discuss the key practical implications for the analysis of plant breeding trials and laboratory-based -omics studies.

## Introduction

In experiments designed for screening a large number of treatments, there is frequently a limitation on the total number of experimental units that can be accommodated. This often means that the treatments of interest are each tested on just a single unit. In such settings, local control becomes a challenging issue. One very common approach employs standards or checks that can be replicated on a larger number of experimental units. Such designs are used in different areas, but perhaps the most frequent application is in plant breeding programs, where in early generations the amount of seeds available for new lines generated in the program is so limited that only a single plot per line can be accommodated. To the best of our knowledge, plant breeding is also the first area where such designs have been developed and employed (Roemer, 1930, p.135-155; Kempton, 1984). The name in plant breeding for these types of experiment is *augmented design* (Federer, 1961). Because of the importance of plant breeding as an area of application of augmented designs, we will henceforth employ the following terms:

(i) Plots: the experimental units in field experiments with crops.

(ii) Test lines: the treatments of interest, i.e. new genotypes obtained from parental crosses in a plant breeding program. A test line is allocated to just a single plot.

(iii) Check or check type: A treatment that is replicated on a substantial share of the plots in order to allow for local control. A check is typically an established commercial variety or a long-standing parental line used for comparative purposes in a breeding program.

There are many different ways in which check plots can be used for local control. A comprehensive review of such methods is given by Kempton (1984) and by Kempton and Gleeson (1997). Here, we will focus attention on the use of blocking as the method of local control. The idea of blocking involves grouping plots into homogeneous groups, called blocks, and then allocating treatments to plots within blocks in randomized fashion. The original set of papers popularizing the idea of using blocking in experiments where the treatments of interest cannot be replicated, and that also coined the term augmented design, is Federer (1956a, 1956b, 1956c). The first proposal involved a randomized complete block design (RCBD) for a small set of replicated checks, meaning that each block comprises the full set of checks, with one plot allocated to each check. These blocks are then *augmented* with the unreplicated test lines, hence the name of the design. The checks and test lines allocated to a block are subsequently completely randomized within the block.

The objective of this paper is to provide a review and comparison of analysis options for augmented designs, focusing on the estimation of adjusted means or values for the test lines. As will be elaborated in some detail, for designs with one-way blocking these are generally of the form

$$\hat{y}_{ij} = y_{ij} - a_j \ , \tag{1}$$

where $y_{ij}$ is the observed response (yield etc.) of the $i$-th test line grown in the $j$-th block and $a_j$ is an adjustment that removes the effect of the $j$-th block (see, e.g., Petersen, 1994, p.167). In this paper, we will make use of an example given by Petersen (1994) on a one-dimensional augmented design for grain yields (kg/ha) on 30 test lines of durum wheat and $k = 3$ check types (st, ci and wa) in $s = 6$ blocks of size $v = 8$, $s = 6$ (Table 1). The analytical problem posed by datasets such as that in Table 1 is how to best compute the adjustment $a_j$ in eq. (1) pertaining to the $j$-th block.

| Block | | | | | | | | | | | |
|---|---|---|---|---|---|---|---|---|---|---|---|
| 1 | | 2 | | 3 | | 4 | | 5 | | 6 | |
| st | 2972 | st | 3122 | st | 2260 | st | 3348 | st | 1315 | st | 3538 |
| 14 | 2405 | ci | 3023 | 18 | 2603 | 9 | 2268 | 2 | 1055 | 29 | 2915 |
| 26 | 2855 | 4 | 3018 | 27 | 2857 | 6 | 2148 | 21 | 1688 | 7 | 3265 |
| ci | 2592 | 15 | 2477 | ci | 2918 | ci | 2940 | wa | 1625 | ci | 3483 |
| 17 | 2572 | 30 | 2955 | 25 | 2825 | wa | 2850 | ci | 1398 | 1 | 3013 |
| wa | 2608 | 3 | 3055 | 28 | 1903 | 20 | 2670 | 10 | 1293 | wa | 3400 |
| 22 | 2705 | wa | 2477 | 5 | 2065 | 11 | 3380 | 8 | 1253 | 12 | 2385 |
| 13 | 2391 | 24 | 2783 | wa | 3107 | 23 | 2770 | 16 | 1495 | 19 | 3643 |

Table 1. Treatments and data from Petersen (1994). For each block, the first column identifies the treatments (three check types, st, ci and wa, and test lines 1-30). The second column reports the yield in kg/ha.

Our exposition is centered on eq. (1), because this equation is intuitively appealing and will be easily grasped by many users of augmented designs. Adjustments of the form (1) are often used with -omics data in molecular biology and agricultural field trials. In the laboratory-based analysis of -omics data, blocks correspond to groups of samples processed together in batches and replicate reference samples are added to each batch to enable adjustments for batch effects (Walker et al., 2008; Schuyler et al., 2019; Van Gassen et al., 2020; Jiang et al., 2026; Trussart et al., 2026). Several options are available for one-way blocking to compute the correction, including in particular the analysis of covariance (ANCOVA) method proposed by Atiquallah and Cox (1962) and generalized least squares (GLS) estimation based on mixed models, using Residual Maximum Likelihood (REML), Best Linear Unbiased Estimation (BLUE) for fixed effects, and Best Linear Unbiased Prediction (BLUP) for random effects (Galwey, 2006). It is not obvious, however, in which cases these options concur, which method is preferable when they differ, and how the methods can be extended to two-way blocking. We therefore undertake a detailed comparison and evaluation of ANCOVA and GLS methods, making use of recent results on the generation of augmented row-column designs from contractions as proposed for agricultural field trials. To assess the properties of contending methods, we are particularly interested in closed-form results. Implications of our results for the choice of method of analysis in molecular biology and agricultural field trials are considered in the discussion.

Augmented designs with one-way blocking were the first types of augmented design to be proposed (Federer, 1961; Atiqullah and Cox, 1962; Herzberg and Jarrett, 2007; Haines, 2021). Subsequently, the idea was extended to row-column designs (Federer and Raghavarao, 1975; Lin and Poushinsky, 1983; Federer and Crossa, 2005; Piepho and Williams, 2016; Vo-Thanh and Piepho, 2020). Recently, it has been observed that augmented row-column designs can be conveniently generated from auxiliary designs (Bailey and Haines, 2025), or contractions (Patterson and Williams, 1976), only involving the checks. Bailey and Haines (2025) focused on the case where the contraction takes the form of a square array. Piepho and Williams (2026) extended the idea to rectangular arrays. Previous work related to contractions focused on the generation of efficient augmented row-column designs. Here, we are primarily interested in the potential role of contractions in the analysis of such designs. Our main interest is in adjustments of the form in eq. (1) and their extension to row-column layouts. As will be demonstrated in this paper, the link of the analysis of augmented designs to design construction from contractions is then particularly instructive. In particular, special cases of the adjustment for test lines can be directly linked to special forms of the contraction, corresponding to well-known design structures, i.e. incomplete block or row-column designs.

The plan for the remainder of the paper is as follows. In the next section, we will consider the case of one-way blocking in detail. After providing a review of past developments, our main result in that section will be a proof that an ANCOVA-type of adjustment in eq. (1) is, in fact, equivalent to a GLS fit of the linear model with fixed treatment and random block effects. In the subsequent section, the case of two-dimensional blocking will be explored. The exposition will focus on the use of contractions, using these to establish our key results regarding the adjustment for row and column effects in augmented designs. Several examples will be presented for illustration. The paper ends with a discussion of the practical implications of our main results.

## The one-dimensional case

Here, we consider the case where a single blocking factor is used for adjustments. In field trials, a block corresponds to a group of plots displaying relatively homogeneous yielding ability. With -omics data, a block corresponds to a batch of samples processed together in the lab.

**Review of past developments:** The use of control treatments (checks) to adjust non-control observations (test lines) in large, unreplicated plant breeding experiments goes back to the late $19^{th}$ century, see Kempton (1984) for an historical overview. That paper also describes the many *ad hoc* formulae used to carry out the adjustments prior to the first publication onANCOVA (Sanders, 1930; also see Yates, 1936; Cox and McCullagh, 1982). After that, many, perhaps most authors made use of ANCOVA, while other adjustments continued to be used, typically on the grounds of simplicity. In 1962 Atiqullah and Cox gave a careful analysis of three approaches (denoted methods A, B and C) to adjusting the test lines and concluded that the use of ANCOVA (method A) was the most efficient of the three. The comparison of ANCOVA was made particularly with analysis based on direct differences of test line plot values with the local mean (mean in the same block) of the check plots (method B). A more recent development is the use of linear mixed models analysed using REML, see Galwey (2006). Such analyses will deliver GLS estimates (with REML estimates of variances and covariances), i.e., BLUEs of the means of the checks. One might expect these estimates to coincide with those using ANCOVA, and this is indeed the case when blocks are modelled by random effects. The link, however, does not extend to two dimensions, as elaborated in the next section.

**Our key analytical results:** We start by assuming an augmented design with $s$ blocks (batches) each comprising $v \geq s$ components with $k$ replications of a check and the remainder being unreplicated test lines. We assume the randomization-based mixed-effects model

$$y = X\tau + Z_C\gamma + \varepsilon \tag{2}$$

where $y$ is the response vector of length $n$, $X$ is the $n \times v^*$ design matrix for fixed treatment effects $\tau$ for both test lines and the check, $v^* = (v - k)s + k$, $Z_C$ is the $n \times s$ design matrix for random block effects $\gamma$ with $n = vs$, and $V(y) = \sigma^2 I_n + \sigma_C^2 Z_C Z_C'$ with $I_n$ the identity matrix.

Then following de Hoog *et al*. (1990) we can use the reduced model for $\bar{P}_n y$ to obtain BLUPs for $\gamma$, where the sweep operator $\bar{P}_n = I_n - P_n$ with $P_n = X(X'X)^{-1}X'$ is the $n \times n$ projection matrix for treatments (James and Williams, 2024), i.e.

$$\hat{\gamma} = \sigma_C^2 Z_C'(\bar{P}_n V \bar{P}_n)^+ \bar{P}_n y = \sigma_C^2 Z_C'(\bar{P}_n V \bar{P}_n)^+ y \tag{3}$$

where $M^+$ is the Moore-Penrose inverse of matrix $M$ [Searle et al., 1992, § 7.4; de Hoog et al., 1990, eq. (1)]. But when the sweep matrix $\bar{P}_n$ operates on each unreplicated test line, the result is zero and so this means that all but the $k$ rows and columns corresponding to the check plots in eq. (3) will be annihilated. Hence eq. (3) reduces to calculating BLUPs for a design with $s$ blocks, each with $k$ components.

In what follows it will be assumed that the model in eq. (2) has been reduced to the checks, omitting the observations on test lines as these get annihilated. In other words, we define $\dot{X}$ as the $\dot{n} \times k$ design matrix for checks, where $\dot{n} = ks$, $\dot{Z}_C$ as the $\dot{n} \times s$ design matrix for blocks and $\dot{V} = \sigma^2 I_{\dot{n}} + \sigma_C^2 \dot{Z}_C \dot{Z}_C'$. Then using the general inverse form for a projection matrix, namely $(I + aP)^{-1} = I - \frac{a}{1+a} P$

$$\sigma_C^2 \dot{Z}_C' (\overline{P_{\dot{n}}} V \overline{P_{\dot{n}}})^+ = \frac{\sigma_C^2}{\sigma^2 + k\sigma_C^2} (I_s - s^{-1} 1_s 1_s') \otimes 1_k'.$$

giving BLUPs for the *j*th block effect as

$$BLUP\left(\gamma_j\right) = \frac{k\sigma_C^2}{\sigma^2 + k\sigma_C^2} (\bar{y}_j - \bar{y}_.) \tag{4}$$

where $\bar{y}_j$ is the arithmetic mean of the $k$ checks in block $j$ and $\bar{y}_.$ is the overall mean for checks $(j = 1 \ldots s)$. Hence eq. (4) represents the GLS adjustment for test lines in block $j$, and it can be used in eq. (1) in place of $a_j$.

The sweep for treatments will automatically adjust $\hat{\gamma}$ in eq. (3) when there is more than one type of check. In other words, the total of $k$ checks in each block can comprise multiple check types with varying numbers of replications. However, for the ANCOVA correction in eq. (4) to remain valid, each particular check type should be replicated the same number of times in every block, i.e. check types are orthogonal to blocks (John and Williams, 1995).

The form of $\dot{X}$ considered here covers the familiar RCBD as a special case, but could also be a generalized randomized block design for check types (Addelman, 1969). Moreover, the adjustment can be seen to correspond to the ANCOVA approach (method A) in Atiqullah and Cox (1962, § 4) by noting that the shrinkage factor, $\frac{k\sigma_C^2}{\sigma^2 + k\sigma_C^2}$, equals the slope in the regression of a test line plot value on the mean of the check plots in the same block.

If the blocks in eq. (2) are assumed to be fixed, the ordinary least squares (OLS) solution would just correspond to a simple block adjustment of test lines using the appropriate block check means, i.e. $\hat{\gamma} = \dot{Z}_C' (\overline{P_{\dot{n}}} V \overline{P_{\dot{n}}})^+ y = \{\bar{y}_j - \bar{y}_.\}$ [Searle, 1987, eq. (78); de Hoog et al., 1990, eq. (6)], the BLUE for block effects when a sum-to-zero restriction is imposed. This simple block adjustment corresponds to method B in Atiqullah and Cox (1962). It is also the method proposed by Federer (1956a), and the fixed-effects model is the one typically used for studying the average efficiency factor of blocked designs (John and Williams, 1995).

We used the sweep operator here to obtain the BLUE and BLUP of the block effects. There are, of course, other derivations of these effect estimators in mixed models. However, the sweep operator provides a very succinct derivation of analytical expressions for the special case considered here, and it allows proving that the test lines have no role in these estimators.

## The two-dimensional case

In this section, we consider designs with two orthogonal blocking factors. In field experiments, the block factors correspond to rows and columns of plots in a rectangular layout. With omics data, if microplates are used for lab analysis, blocks pertain to rows and columns of wells on the microplate (Piepho and Williams, 2026). Alternatively, rows and columns may pertain to batches and processing order of samples within batches.

We will now consider a $v \times s$ augmented row-column design, providing new closed-form results from which properties of corrected test line values can be inferred. We assume that in each column of the design there will be $k$ checks and $(v-k)$ test lines, i.e. $(v-k)s$ test lines overall. We will address the situation where there are $k$ check types appearing once in each column. We further assume that each row will have $r_h$ ($h = 1 \ldots v$) checks and $s - r_h$ test lines. Where the parameters $v$, $s$ and $k$ allow, we aim for equal $r_h$ for each row of the augmented design; otherwise they will differ by no more than one.

As will be shown in this section, adjustments in the case of row and column blocking are generally of the form

$$\hat{y}_{ijh} = y_{ijh} - a_{jh} \ , \tag{5}$$

where $y_{ijh}$ is the observed response (yield etc.) of the $i$-th test line grown in the $j$-th row and $h$-th column, and $a_{jh}$ is an adjustment that removes the effects of the $j$-th row and $h$-th column, and that is estimated exclusively from the check plots.

It is convenient to first describe a $k \times s$ row column design called a contraction. Piepho and Williams (2026) describe in detail how a contraction can be used to generate an augmented row-column design. Briefly, the construction of the augmented design starts with a contraction for $v$ pseudo-treatments with the $h$th pseudo-treatment replicated $r_h$ times in a $k \times s$ array and we define $r' = (r_1 \ldots r_v)$. We assume that the contraction is a binary design and look for an optimal or near-optimal row-column design. Note that here we use the term ‘pseudo-treatments’ for the components of the contraction, rather than the more common term ‘treatments,’ and that these $v$ pseudo-treatments serve as an auxiliary device to allocate checks to the plots of the augmented design; they are not identical to the treatments of the augmented design.

To provide the connection between the augmented design and its contraction, consider a $v \times s$ array (the augmented design) including test lines and checks. From the contraction an augmented row-column design can be constructed in a $v \times s$ array as follows:

1. Label the test lines from 1 through $(v-k)s$
2. Label the check types from $(v-k)s + 1$ through $v^* = (v-k)s + k$
3. If pseudo-treatment $l$ ($l = 1 \ldots v$) is in position $(i,j)$ of the contraction $(i = 1 \ldots k, j = 1 \ldots s)$, then place check $(v-k)s + i$ in position $(l,j)$ of the augmented design
4. Fill the remaining $(v-k)s$ empty positions of the augmented design with the test lines

**Example 1:** Suppose for $v = s = 5$ and $k = 3$, the contraction is given by the row-column design in Table 2 and the associated augmented design is the square array in Table 3. The pseudo-row labels of the contraction are used to specify the check types and the pseudo-treatments, pseudo-columns correspond to the rows, columns respectively in the augmented design. For example, pseudo-row 1 and pseudo-column 1 in the contraction contain pseudo-treatment 2. Hence in the augmented design the first check-type (number 11) is located in row 2 of column 1.

| | | Pseudo-column | | | | |
|---|---|---|---|---|---|---|
| | | 1 | 2 | 3 | 4 | 5 |
| | 1 | 2 | 4 | 5 | 1 | 3 |
| Pseudo- | 2 | 5 | 3 | 2 | 4 | 1 |
| row | 3 | 1 | 2 | 3 | 5 | 4 |

Table 2. A 3 x 5 row-column design for 5 pseudo-treatments

Then the associated augmented design would be the square array in Table 3.

| | | Column | | | | |
|---|---|---|---|---|---|---|
| | | 1 | 2 | 3 | 4 | 5 |
| | 1 | 13 | 3 | 5 | 11 | 12 |
| | 2 | 11 | 13 | 12 | 7 | 9 |
| Row | 3 | 1 | 12 | 13 | 8 | 11 |
| | 4 | 2 | 11 | 6 | 12 | 13 |
| | 5 | 12 | 4 | 11 | 13 | 10 |

Table 3. An augmented row-column design for 10 test lines and 3 check types (numbered 11, 12 and 13)

For an augmented row-column design we assume the model

$$y = X\tau + Z_R\rho + Z_C\gamma + \varepsilon \tag{6}$$

where $Z_R$ is the $n \times v$ design matrix for random row effects $\rho$, $Z_C$ is as defined with eq. (2) with blocks now denoted as columns, and $V(y) = \sigma^2 I_n + \sigma_R^2 Z_R Z_R' + \sigma_C^2 Z_C Z_C'$. Then by straightforward extension of the one-dimensional case we can use the reduced model for $\bar{P}_n y$ to obtain the BLUPs for $\rho$ and $\gamma$, i.e.

$$\begin{pmatrix} \hat{\rho} \\ \hat{\gamma} \end{pmatrix} = \begin{pmatrix} \sigma_R^2 \dot{Z}_R' \\ \sigma_C^2 \dot{Z}_C' \end{pmatrix} (\bar{P}_n V \bar{P}_n)^+ \bar{P}_n y \tag{7}$$

As in the one-dimensional case, when the sweep $\bar{P}_n y$ operates on the observations for test lines, these are annihilated, meaning that the BLUPs of row and column effects are effectively computed from only the check plot data. Furthermore, we can obtain the same results as in eq. (7) by analysing the row-column contraction with:

(i) The fixed effects of pseudo-rows corresponding to check types

(ii) The random effects of pseudo-columns and pseudo-treatments corresponding to rows and columns of the augmented design, respectively.

Where there is just one check type in each column of the augmented design, the contraction becomes an incomplete block design; i.e. the term in (i) above is not needed.

In the case of fixed rows and columns, we note that Piepho and Williams (2026) give the quantity

$$B^* = \begin{pmatrix} sI_v & 0 \\ 0 & vI_s \end{pmatrix}^{-1/2} B \begin{pmatrix} sI_v & 0 \\ 0 & vI_s \end{pmatrix}^{-1/2} \text{ with}$$

$$B = \begin{bmatrix} r^\delta - \frac{1}{s}W & N_C - \frac{1}{s}r^\delta J_{v,s} \\ N_C' - \frac{1}{s}J_{s,v}r^\delta & kI_s \end{bmatrix}, \tag{8}$$

where $N_C$ is the $v \times s$ column incidence matrix for the contraction and $W = N_R N_R'$ is its $v \times v$ row concurrence matrix. Then $B$ is the left-hand side of the OLS reduced normal equations for estimating pseudo-columns and pseudo-treatments (i.e. eliminating pseudo-rows),

The question of any ANCOVA-type adjustments, i.e. independent row and column terms, can be addressed by consideration of the contraction. This would require pseudo-treatments to be orthogonal to pseudo-columns, i.e. a randomized complete block design with $v = s$ for a single check type. For multiple check types, orthogonality would imply a Latin square design with $v = k = s$. In neither situation could additional test lines be accommodated in the augmented design. It follows as our key result that there can be no ANCOVA-type adjustment in augmented row-column designs of the type considered here.

**Example 2:** Petersen (1994) gives a one-dimensional augmented design for grain yields (kg/ha) on 30 test lines of durum wheat and $k = 3$ check types (st, ci and wa) in $s = 6$ blocks of size $v = 8$, $s = 6$ (Table 1).

Analysis via the model in eq. (2) gives an estimated error of 91193 and block variance component of 434198. So taking for example test line 1 in block 6, the mean of the 6 check types is 3474 with overall check type mean of 2721. The GLS estimated mean is 2039 which, from eq. (4), represents an ANCOVA-type downward adjustment from the Table 3 value of

$$BLUP(\gamma_6) = \frac{434198*3}{91103+434198*3}\{3474 - 2721\} = 704. \tag{9}$$

The OLS adjustment would just be $\{3474 - 2721\} = 753$, as given by Petersen (1994, Table 5.9).

**Example 3:** For 8 treatments in a $3 \times 6$ array, we obtain from CycDesigN (VSNi, 2025) the efficient row-column design with unequal replication of treatments in Table 4. By way of an example we can use this design as a contraction for $v = 8$, $s = 6$ and $k = 3$ and, using steps 1. to 4. described above, accordingly reorder the plots in each block of Table 4 to give the augmented row-column design in Table 5.

| | | Column | | | | | |
|---|---|---|---|---|---|---|---|
| | | 1 | 2 | 3 | 4 | 5 | 6 |
| | 1 | 8 | 1 | 6 | 5 | 7 | 4 |
| Row | 2 | 7 | 4 | 2 | 3 | 5 | 6 |
| | 3 | 6 | 5 | 1 | 8 | 2 | 3 |

Table 4. A $3 \times 6$ row-column design for 8 treatments

| | | Column | | | | | |
|---|---|---|---|---|---|---|---|
| | | 1 | 2 | 3 | 4 | 5 | 6 |
| | 1 | wa | 30 | ci | 6 | 21 | 12 |
| | 2 | 17 | 15 | 5 | 9 | st | wa |
| | 3 | st | 4 | 27 | 11 | 16 | ci |
| Row | 4 | 22 | ci | wa | 23 | 2 | st |
| | 5 | 13 | 24 | st | wa | 10 | 19 |
| | 6 | ci | 3 | 18 | st | wa | 29 |
| | 7 | 14 | st | 28 | ci | 8 | 1 |
| | 8 | 26 | wa | 25 | 20 | ci | 7 |

Table 5. An augmented row-column design for 30 test lines and 3 check types.

In Figure 1(a) we have plotted the estimated column OLS vs GLS effects for the one-dimensions analysis of the Petersen (1994) grain yield data. As expected, there is a direct linear relationship with slope given by the coefficient in eq. (9). This linear relationship is expected because the OLS adjustment equals the block mean minus the overall mean based on the check type data, which in turn is proportional to the GLS adjustment in eq. (4), as explained in the section on the one-dimensional case. But for the corresponding two-dimensional plot in Figure 1(b), the result is not strictly linear. In other words, the two-dimensional GLS results do not correspond to any ANCOVA-type row-column adjustment.

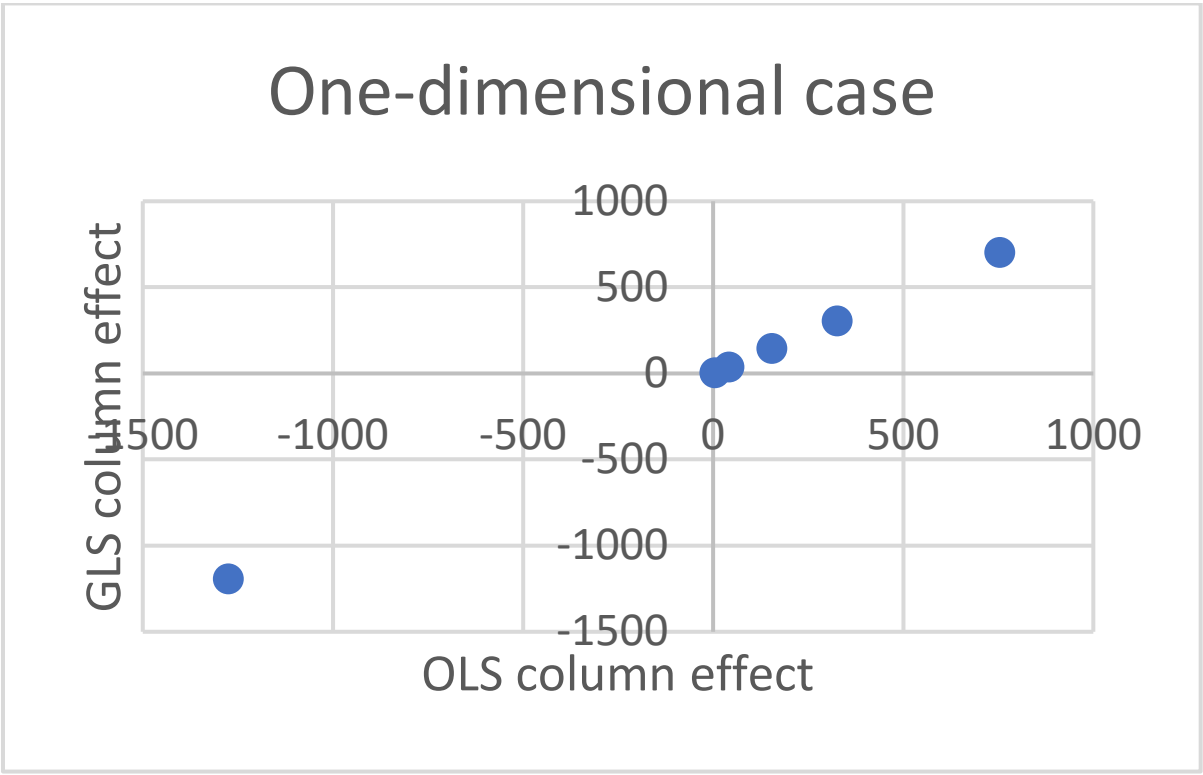

(a)

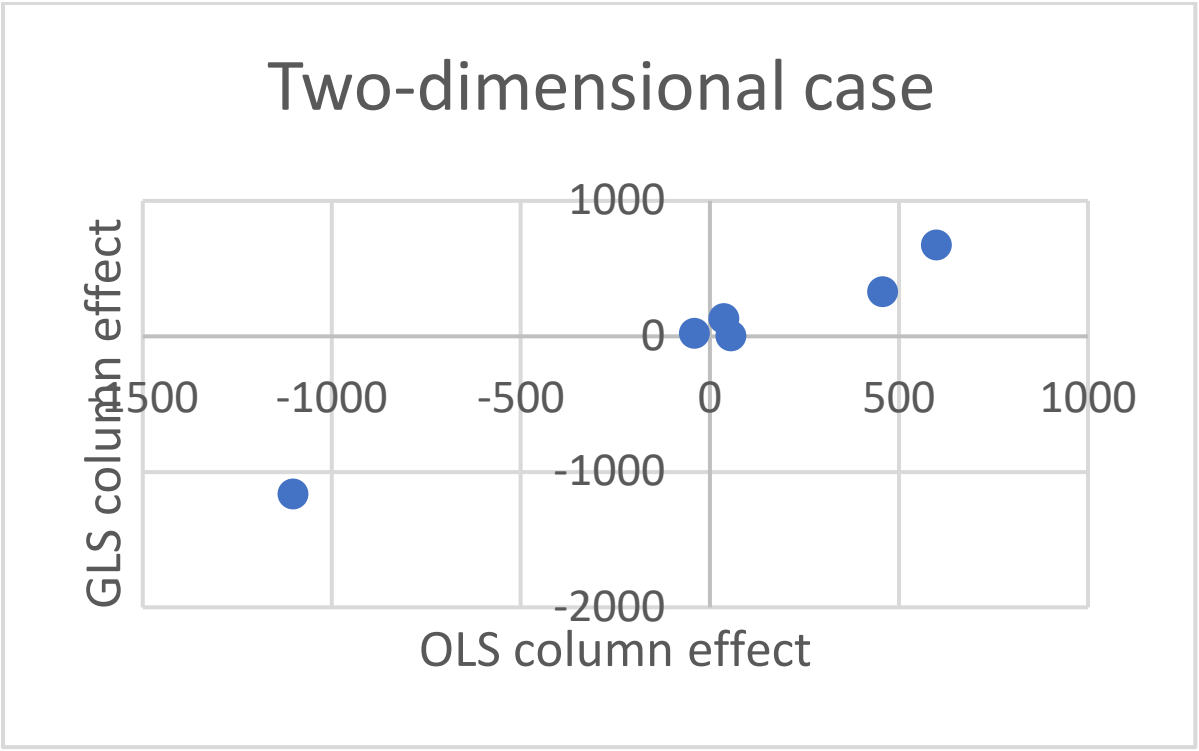

(b)

Figure 1. Plots of OLS vs GLS column effects for (a) one-dimensional and (b) two-dimensional analyses.

# Discussion

This paper has investigated the link between ANCOVA adjustment of test line observations as proposed by Atiqullah and Cox (1962) and GLS based on a model with fixed treatment effects and random block effects, involving a solution of the mixed model equations providing BLUE of test line effects and BLUP of block (batch) effects. It was shown that the two approaches agree for augmented designs with one-way blocking, but that an extension to two-way blocking is not forthcoming. The agreement in the case of one-way blocking is very useful particularly in applications where so far ANCOVA-type adjustments play an important role, as is the case in the analysis of -omics data. It is very common practice with -omics data to apply corrections of the type given in eq. (1) and then proceed in subsequent analyses that adjusted values $\hat{y}_{ij}$ behave in the same way as the original observations $y_{ij}$, even though the adjustment for batch effects induces correlations among the adjusted values. The equivalence with GLS makes it clear that adjusted values $\hat{y}_{ij}$ are in fact BLUE of treatment effects under the model in eq. (2). Importantly, these BLUE are not stochastically independent but correlated with correlation matrix that is readily available via the GLS solution to the mixed model equations. This, in turn, suggests two competing methods of analysis that account for the correlation among adjusted values, which are well established in the context of variety testing (Verbyla, 2023). Either the empirical BLUE of treatment effects and their associated estimated variance-covariance matrix are carried forward in full to the targeted downstream analyses using a meta-analytic approach, or the raw data are analysed in a single stage, circumventing the initial adjustment stage and instead integrating random block effects into the targeted analysis.

To those accustomed to ANCOVA-type adjustment in case of one-way blocking it may come as a disappointment that this method cannot be extended to designs with two-way blocking. The good news is that adjustment as in eq. (1) for one-way blocking can still be used with two-way blocking as shown in eq. (5), even though the adjustment terms for rows and columns are no longer of an ANCOVA-type. In fact, one can always use the sum of BLUPs of row and column effects in place of $a_{jh}$ in eq. (5), and the adjusted values will then be BLUE of the test line means (Piepho et al., 2013).

A further important general result is that regardless of the form of blocking, unreplicated test lines provide no information on the adjustment for block effects when test line effects are modelled as fixed. This suggests that the generation of augmented designs needs to focus on the check plots. A particularly appealing way to achieve this is available when the augmented design can be generated via contractions. If a design for checks is generated from a contraction, randomization for checks and test lines is done separately, the randomization of the latter occurring at the stage where the design for check is augmented with the test lines.

Randomization of unreplicated test lines may be restricted in practice. For example, many breeders have test lines originating from a crossing population with a simple family structure. They frequently keep individual test lines of the same family spatially close to facilitate visual within-family comparisons of test lines, meaning that there is no fully randomized allocation of test lines to plots. The fact that the adjustments as per eqs. (1) and (5) depend exclusively on the check plots when treatments are modelled by fixed effects suggests that this restriction on randomization should not cause any bias.

It should be mentioned that plant breeders may also choose to model test line effects as random. For example, breeders routinely require an estimate of heritability, assessing the fraction of the phenotypic variance that is due to genetic effects. Also, the exploitation of pedigree records or genetic marker information for genomic prediction requires fitting random test line effects with correlation structure representing genetic relationships (Falconer and Mackay, 1996; van Raden, 2008). An important consequence of modelling test line effects as random is that test lines contribute information on block effects. To see this, it may be noted that with random test lines the fixed treatment effects in $X\tau$ [eqs. (2) and (6)] only comprise effects for the check types, including the extra level for test lines (Piepho et al., 2006). Hence, the sweep for fixed treatment effects, $\bar{P}_n y$ , no longer annihilates the test line observations, and this corresponds with the fact that test lines contribute to the estimation of block effects (also see the Appendix). In case of a restriction on randomization for test lines to account for family structure this will be problematic, because the lack of randomization may cause confounding of genetic and block effects. A way to avoid such bias is to initially analyse the data using a model with fixed treatment effects, and then in a second stage to fit a mixed model to the BLUE of test line effects which has a fixed intercept, random test line effects with the desired genetic correlation structure, and variance-covariance structure for the residual error equal to that of the BLUE obtained in the first stage (Verbyla, 2023).

The idea to use ANCOVA for local control in this context is originally due to Yates (1936), who proposed to regress plot data for test lines onto a covariate given by the mean of checks in the same block in fully replicated experiments. Kempton (1984, p. 226), in reviewing this history, states the following: “If the check varieties show a different response to changes in soil fertility from the majority of the test lines, adjustment by checks [here he refers to direct differences between test line and check plots, i.e. method B in Atiqullah and Cox (1962)] will increase rather than decrease the experimental error when comparing test lines. This was a major concern among American workers and led to a gradual disenchantment with the method (…). When the test material is replicated, the danger of misadjustment may be avoided by applying a regression adjustment to test plot yields based on the mean of the local check plot yields […], rather than simple differencing.” And he continues: “This is also possible if only a proportion of the test plots can be replicated, or if additional replicated standard varieties are included in place of some test plots […]. An analysis of covariance is then first carried out on the replicated material and the estimated regression coefficient used for adjusting replicated test lines.” This specific ANCOVA approach no longer works, if none of the test lines are replicated, as is the case in augmented designs. The main idea of Atiqullah and Cox (1962) to circumvent this problem is to assume a model with random block effects (their method A). This then allows deriving a regression coefficient for the regression of a test line plot on the mean of the checks in the same block, despite the lack of replication for the test lines. It should be acknowledged, however, that this approach assumes that all observations in the same block, whether they stem from checks or from test lines, have identical variance and also identical pairwise covariance. This assumption is problematic if checks respond very differently to changes in fertility than test lines (Kempton, 1984, p.226). For the ANCOVA adjustment via method A of Atiqullah and Cox (1962), or the equivalent GLS approach advocated here to work properly, it is crucial to select check types responding similarly to environmental gradients as the test lines under study.

## Appendix

Here, we focus on the one-dimensional case and consider the question whether the BLUP of block effects is of ANCOVA-type, i.e. depends on the check plots only, when test line effects are independently and identically distributed with constant variance $\sigma_G^2$. The variance-covariance matrix to be used in eq. (2) is $V(y) = D + \sigma_C^2 Z_C Z_C'$, where $D$ is a diagonal matrix with diagonal elements equal to $\sigma^2$ for checks and $\sigma^2 + \sigma_G^2$ for test lines. The BLUP of $j$th block effect equals

$$BLUP\left(\gamma_j\right) = \frac{\sigma_C^2}{\left(\sum_i w_{ij}\right)^{-1} + \sigma_C^2}\left(\tilde{y}_j - \tilde{y}_.\right) \tag{10}$$

where in difference to eq. (4) the block mean $\tilde{y}_j$ is a weighted average of all observations (checks and test lines) in the $j$th block with weights $w_{ij} = \sigma^{-2}$ for checks and $w_{ij} = (\sigma^2 + \sigma_G^2)^{-1}$ for test lines and $\tilde{y}$ is the arithmetic mean of block means $\tilde{y}_j$, showing that test line effects contribute to the estimate of the block effect. This estimator of not of an ANCOVA-type because it involves not only the check plots but also the test line plots. Again, $(\tilde{y}_j - \tilde{y}_.)$ equals the BLUE of block effects $\gamma_j$ when these are modelled as fixed. Note that eq. (10) reduces to eq. (4) when test lines are modelled as fixed, meaning that $w_{ij} = \sigma^{-2}$ for checks and $w_{ij} = 0$ for test lines.